\documentclass[
    aps,
    pre,
    reprint,
    onecolumn,
    superscriptaddress,
    longbibliography,
    nofootinbib,
    floatfix,
    showkeys
]{revtex4-2}
\usepackage{algorithm}
\usepackage{algpseudocode}
\usepackage{amsmath,amssymb}
\usepackage[utf8]{inputenc}
\usepackage[T1]{fontenc}
\algrenewcommand\algorithmicrequire{\textbf{Input:}}
\algrenewcommand\algorithmicensure{\textbf{Output:}}

\usepackage{algpseudocode}
\usepackage{caption}

\DeclareCaptionType{boxedalgorithm}[Algorithm][List of Algorithms]

\usepackage{amsmath}
\usepackage{amssymb}
\usepackage{bm}

\usepackage{graphicx}
\usepackage{booktabs}
\usepackage{multirow}
\usepackage{xcolor}

\usepackage[
    colorlinks=true,
    linkcolor=blue,
    citecolor=blue,
    urlcolor=blue
]{hyperref}

\graphicspath{{figures/}}

\begin{document}

\title{Financial Contagion Dynamics: An Effective-Network Susceptible–Infected Model}


\author{Ixandra Achitouv}
\email{ixandra.achitouv@cnrs.fr}
\affiliation{
    Sorbonne Universit\'e, CNRS, LIP6,
    F-75005 Paris, France
}
\affiliation{
    Complex Systems Institute of Paris \^Ile-de-France
    (ISC-PIF, UAR3611), Paris, France
}

\author{Theodore Farmachidi}
\affiliation{
    École normale supérieure de Lyon.
}


\begin{abstract}
Financial markets are complex systems in which interactions between assets can facilitate the propagation of financial stress. Understanding how such interactions shape contagion dynamics remains a central challenge in assessing systemic risk. Here, we investigate financial stress propagation at the level of individual stocks using an empirical interaction network constructed from intraday financial correlations. We introduce an Effective-Network Susceptible–Infected (EN-SI) model in which transmission is governed by an effective interaction matrix obtained through row normalization of the baseline network. Applying the model to multiple periods of financial instability, we find that it reproduces both aggregate contagion dynamics and individual stock-level stress trajectories with high accuracy. To assess the role of heterogeneity, we compare this parsimonious description with a model allowing stock-specific transmission rates. Despite introducing substantially more parameters, the heterogeneous model does not systematically improve the fits. Moreover, the inferred transmission rates exhibit a strong inverse relationship with network strength, consistent with the proposed effective interaction matrix. These findings suggest that financial stress propagation can be described by a simple contagion mechanism operating on an appropriately normalized network, highlighting the importance of effective interaction strengths in capturing microscopic financial dynamics.
\end{abstract}

\maketitle


\section{Introduction}

Financial markets are complex systems composed of
interacting assets, whose collective dynamics can amplify
local disturbances and contribute to systemic instability.
Financial contagion, broadly understood as the propagation
of financial shocks across interconnected institutions,
markets, or assets, represents a major challenge for risk
assessment and financial stability
\citep{elliott2014financial,battiston2016price,
bardoscia2017pathways}.
Episodes such as the 2008 global financial crisis and the
COVID-19 pandemic have highlighted how financial
disturbances can spread across markets and undermine
traditional diversification strategies
\citep{luchtenberg2015crisis,tan2022impact}.
Understanding how financial stress propagates through
interactions between individual assets is therefore
essential for characterizing collective market responses
and identifying the mechanisms underlying systemic risk \citep{Billio2012,Battiston2016}.

Over the past decades, complex network theory has provided
a powerful framework for studying financial
interdependencies. In this approach, financial assets are
represented as nodes connected by links describing their
statistical or economic relationships. Networks constructed
from correlations between asset returns have revealed
nontrivial collective structures, including market-wide
fluctuations, sectoral organization, and heterogeneous
connectivity
\citep{mantegna1999hierarchical,plerou2002random,
jiang2014structure}.
Such empirical networks provide a representation of the
organization of financial markets and its evolution under
different market conditions. However, the presence of
statistical correlations does not necessarily imply
direct causal transmission, and identifying how network
structure relates to the dynamics of financial stress contagion
remains an important challenge.

Several approaches have been developed to characterize
financial contagion and risk spillovers. Econometric
methods, including vector autoregressive models and
time-dependent correlation analysis, have been used to
investigate the transmission of shocks between financial
assets and markets
\citep{longstaff2010subprime,nguyen2025community}.
More recently, Nguyen et al.
\citep{nguyen2025community} investigated contagion within
and between communities of stocks, exchange-traded funds,
and cryptocurrencies using high-frequency financial data.
Their results emphasize the importance of system-wide
interactions and suggest that contagion cannot necessarily
be understood solely from the organization of individual
asset communities. While such approaches provide valuable
information about the presence and structure of financial
spillovers, a complementary challenge is to determine
whether the observed temporal evolution of financial
stress can be reproduced by a microscopic dynamical model.

In parallel, statistical physics has developed a broad
range of dynamical models to describe propagation
processes on complex networks. Epidemic models, initially
introduced to investigate the spreading of infectious
diseases, provide a natural framework for studying
contagion-like phenomena in interacting systems
\citep{pastorsatorras2001epidemic,
dodds2005generalized}.
Their application to financial systems has motivated
models of investor behavior, financial crises, and
risk transmission
\citep{shive2010epidemic,demiris2014epidemic,
balci2016fractional}.
In particular, susceptible--infected--susceptible (SIS)
models have been combined with empirical financial
networks to investigate the spatiotemporal organization
of risk propagation. Chen et al.
\citep{chen2023spatiotemporal} showed that the
propagation of perturbations through financial networks
depends strongly on network topology, with highly
connected stocks playing an important role in the
transmission of risk. These findings are consistent
with broader theoretical results showing that network
structure and dynamical processes jointly determine
the propagation of perturbations
\citep{Harush2017,hens2019spatiotemporal}.

Despite these advances, an important question remains:
to what extent can simple epidemic-like dynamics
quantitatively reproduce the observed evolution of
financial stress at the level of individual assets?
Previous studies have largely focused on identifying
statistical spillovers, characterizing network
structures, or investigating propagation patterns
through simulations. A direct comparison between
microscopic contagion dynamics and empirical
stock-level stress trajectories provides an additional
test of the relevance of epidemic models to financial
systems. Furthermore, the appropriate representation
of interactions is not straightforward. A correlation
network may capture the relative organization of
financial dependencies without directly providing
the effective interaction strengths governing
stress propagation. Consequently, apparent
heterogeneity in transmission rates may reflect
either genuine differences between assets or an
inadequate scaling of the underlying network.

In this work, we investigate financial stress
propagation using a susceptible--infected (SI)
model defined on an empirical network of stocks
constructed from intraday financial correlations.
We identify periods of financial instability and
characterize the evolution of individual stock
stress through a normalized volatility-based
observable. We then introduce an effective
interaction network obtained by normalizing the
incoming weights of an empirical adjacency
matrix and infer the transmission dynamics
directly from the observed stock-level trajectories.

We find that this parsimonious model reproduces
both collective contagion dynamics and individual
stress trajectories with high accuracy across
multiple periods of financial instability.
To investigate whether an heterogeneous transmission
rates model is necessary, we compare the effective-network
description with a model assigning an independent
transmission coefficient to each stock. Despite
its substantially larger number of parameters,
the heterogeneous model does not systematically
improve the description of the observed dynamics.

Together, these results support a simple
description of microscopic financial stress
propagation based on SI dynamics and an effective inferred
interaction network. We find that an
appropriate representation of the asset network
can be more important than introducing
stock specific additional fitted parameters (transmission rates), providing
a parsimonious framework for connecting
empirical financial dependencies with
collective contagion dynamics.

\section{Materials and Methods}

\subsection{Data}\label{sec:data}

In this study, we use the publicly available financial dataset
introduced by Nguyen et al.~\citep{nguyen2025community}
in their investigation of community-level contagion across
different classes of financial assets. In what follows, we consider the 146 stock prices of their original dataset from April 2019 to May 2023 with intraday stock prices
sampled at 30-minute intervals, corresponding to 13
observations per trading day during regular US market hours.
The dataset spans different market conditions, including
the COVID-19 pandemic and the period following the
Russian invasion of Ukraine, allowing us to investigate
financial stress propagation across multiple episodes
of market instability.

While Nguyen et al.~\citep{nguyen2025community}
investigated financial contagion using vector autoregressive
(VAR) models to identify statistically significant lagged
dependencies between financial assets, our objective is
different. We use the same empirical stock-price data to
construct a correlation-based interaction network and
investigate whether a microscopic susceptible--infected
(SI) model can reproduce the observed temporal evolution
of financial stress at the level of individual stocks.

The original dataset is available through the authors' public repository\footnote{\url{https://github.com/NguyenPhamNgocAn/Community-Level-Contagion-in-Financial-Markets/tree/main/data}}.

\subsection{Identification of collective crisis periods}\label{sec:crisis_detection}

\begin{figure*}[t]
    \centering
    \includegraphics[width=0.75\textwidth]
    {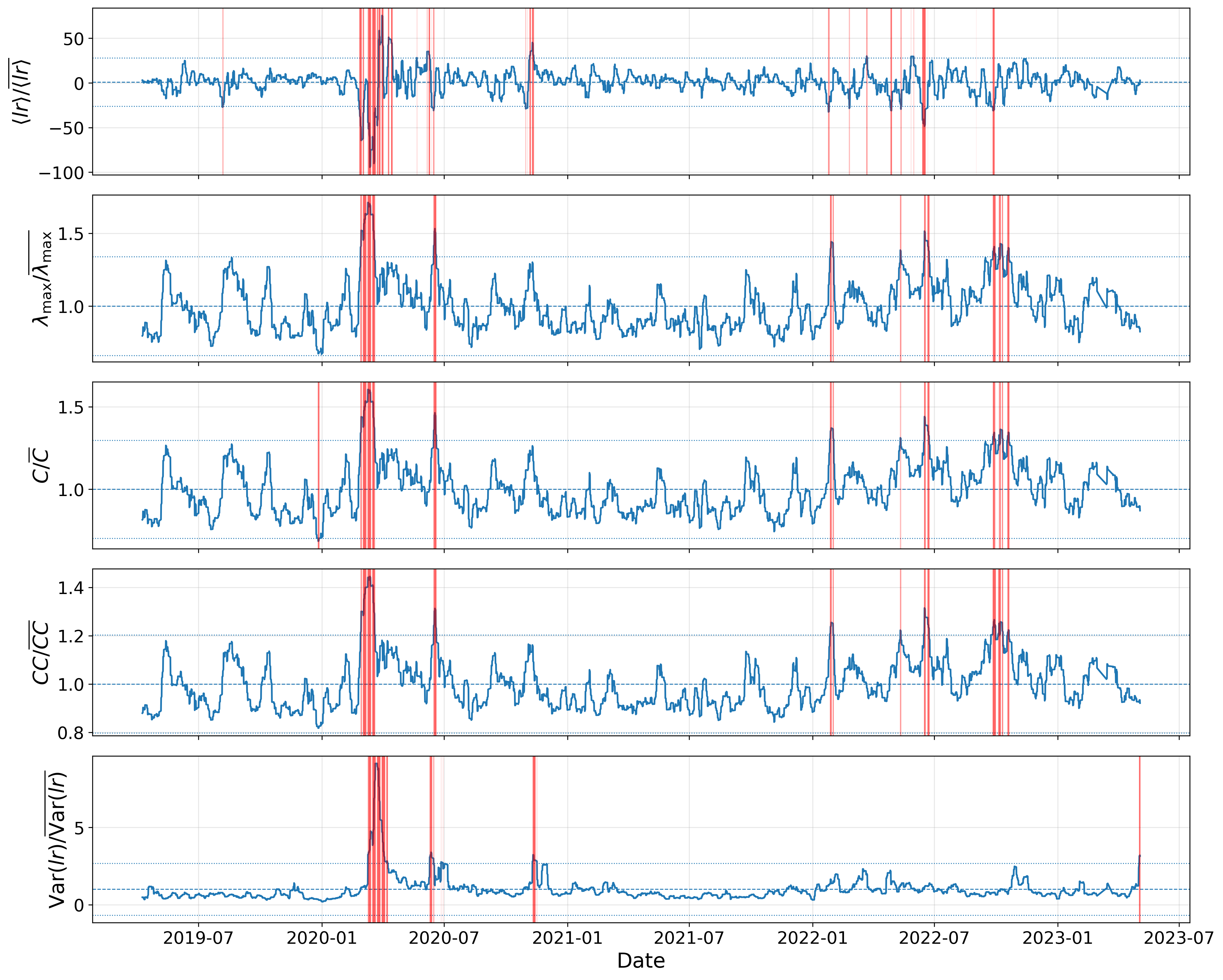}
    \caption{
    Temporal evolution of five normalized observables
    characterizing collective financial dynamics:
    mean logarithmic return, largest eigenvalue of
    the correlation matrix, mean closeness centrality,
    mean clustering coefficient, and variance of the
    mean return (from top to bottom).
    Observables are smoothed over five trading days
    and normalized by their temporal averages.
    Dashed horizontal lines indicate the mean,
    while dotted lines indicate deviations of
    $\pm 2\sigma$.
    Red vertical lines indicate anomalous observations
    satisfying the criterion in
    Eq.~\eqref{eq:crisis_threshold}.
    Collective crisis periods are identified when
    at least two observables exhibit anomalous
    fluctuations within the same episode.
    }
    \label{fig:crisis_observables}
\end{figure*}

Rather than defining periods of financial contagion
\textit{a priori} from known economic events, we identify
episodes of collective financial instability directly
from the stock market price time series.
To this end, we combine observables characterizing
both fluctuations in stock returns and changes in the
structure of the financial interaction network.

We first compute the intraday logarithmic returns
of each stock $i$,
\begin{equation}
r_i(t)=\ln P_i(t)-\ln P_i(t-\Delta t),
\label{eq:log_returns}
\end{equation}
where $P_i(t)$ is the stock price and
$\Delta t=30$ minutes is the sampling interval.
To reduce short-term fluctuations, the returns are
initially smoothed over one trading day, corresponding
to 13 observations.

We then compute the time-dependent correlation matrix
$C_{ij}(t)$ from the smoothed intraday logarithmic
returns. From this matrix, we extract its largest
eigenvalue,
\begin{equation}
\lambda_{\max}(t)
=
\max\left[\mathrm{eig}(C(t))\right],
\label{eq:largest_eigenvalue}
\end{equation}
which characterizes the dominant collective mode of
market fluctuations. An increase in $\lambda_{\max}(t)$
indicates that a larger fraction of the fluctuations
is associated with a common market-wide component \cite{laloux1999noise}.

In parallel, we construct the weighted adjacency matrix
$A_{ij}(t)$ following the method threshold (Eq.~\eqref{eq:filtered_network}).
This approach has been employed in previous studies
of financial correlation networks to retain the
strongest statistical dependencies and characterize
their collective structure
\citep{boginski2005statistical,xu2018efficient,achitouv2025dynamical,achitouv2025inferring}.
Here, we adopt a threshold $\theta=0.5$ to
filter weak correlations and focus on the strongest
interactions between stocks. The resulting network
is characterized by topological observables:
the mean clustering coefficient $\overline{C}(t)$
and the mean closeness centrality
$\overline{\mathcal{C}}(t)$. 
The clustering coefficient measures the
tendency of connected stocks to form densely
interconnected groups, while closeness centrality
characterizes their average proximity to other
stocks through network paths. These quantities
allow us to monitor changes in the organization
of financial interactions.

We also consider the market mean logarithmic return,
defined as the average return over all stocks,
\begin{equation}
\overline{r}(t)
=
\frac{1}{N}\sum_{i=1}^{N}r_i(t),
\label{eq:market_mean_return}
\end{equation}
and its temporal variance,
\begin{equation}
V_r(t)
=
\mathrm{Var}_{\tau\in W(t)}
\left[\overline{r}(\tau)\right],
\label{eq:market_return_variance}
\end{equation}
where $W(t)$ denotes the smoothing window.
Both observables are subsequently smoothed over
five trading days, consistently with the network
observables.

Together, these five observables characterize
complementary aspects of collective financial
dynamics: market-wide returns, fluctuations
in their magnitude, the market
mode, and the topology of the
interaction network. Each smoothed
observable $Y_k(t)$ is then normalized by
its temporal mean,
\begin{equation}
\widetilde{Y}_k(t)
=
\frac{Y_k(t)}
{\langle Y_k\rangle_t},
\label{eq:normalized_observables}
\end{equation}
where $k$ indexes the five observables.

We identify anomalous fluctuations whenever
an observable deviates from its temporal mean
by more than two standard deviations:
\begin{equation}
\left|
\widetilde{Y}_k(t)
-
\left\langle\widetilde{Y}_k\right\rangle_t
\right|
>
2\sigma_k,
\label{eq:crisis_threshold}
\end{equation}
where $\sigma_k$ is the temporal standard
deviation of the normalized observable.

We retain periods
during which at least two distinct observables
satisfy the criterion in
Eq.~\eqref{eq:crisis_threshold}.
For each detected episode, the crisis interval
is defined by the earliest and latest anomalous
observations associated with the episode.

Figure~\ref{fig:crisis_observables} shows
the temporal evolution of the five normalized
observables, together with their $2\sigma$
thresholds and the detected anomalous events.
The strongest collective deviations occur
during the market disruption associated with
the onset of the COVID-19 pandemic in early
2020. Additional episodes are identified
during subsequent periods of market instability,
particularly throughout 2022.

Applying this procedure to the observation period from
April 2019 to May 2023, we identify seven periods of
collective financial instability, summarized in
Table~\ref{tab:crisis_periods}. These episodes are
characterized by anomalous fluctuations in at least
two of the five observables, with the strongest
collective deviations involving all five indicators.
The identified intervals provide the temporal framework
for the subsequent analysis of microscopic financial
stress propagation. Importantly, these periods are
identified directly from empirical market observables,
independently of the SI model and without imposing
predefined crisis dates.

\begin{table*}[t]
\centering
\caption{
Periods of collective financial instability identified
from anomalous fluctuations in at least two market
observables. The table reports the beginning and end
of each period, the number of observables involved,
and their identities.
}
\label{tab:crisis_periods}

\begin{tabular}{c l l c l}
\hline
Crisis & Start & End & $N_{\mathrm{obs}}$ &
Observables \\
\hline

0 & 2020-02-25 14:30 & 2020-04-15 09:30 & 5 &
$\lambda_{\max}$, $\overline{r}$, $V_r$,
$\overline{\mathcal{C}}$, $\overline{C}$ \\

1 & 2020-06-05 13:30 & 2020-06-19 14:30 & 5 &
$\lambda_{\max}$, $\overline{r}$, $V_r$,
$\overline{\mathcal{C}}$, $\overline{C}$ \\

2 & 2020-10-30 13:30 & 2020-11-16 10:30 & 2 &
$\overline{r}$, $V_r$ \\

3 & 2022-01-24 11:00 & 2022-02-01 10:00 & 4 &
$\lambda_{\max}$, $\overline{r}$,
$\overline{\mathcal{C}}$, $\overline{C}$ \\

4 & 2022-05-11 12:00 & 2022-05-12 15:30 & 4 &
$\lambda_{\max}$, $\overline{r}$,
$\overline{\mathcal{C}}$, $\overline{C}$ \\

5 & 2022-06-13 10:30 & 2022-06-23 15:00 & 4 &
$\lambda_{\max}$, $\overline{r}$,
$\overline{\mathcal{C}}$, $\overline{C}$ \\

6 & 2022-09-14 15:30 & 2022-10-24 10:00 & 4 &
$\lambda_{\max}$, $\overline{r}$,
$\overline{\mathcal{C}}$, $\overline{C}$ \\

\hline
\end{tabular}
\end{table*}

\subsection{Identification of stocks exhibiting stress}
\label{sec:stock_filtering}

\begin{figure*}[!t]
    \centering
    \includegraphics[width=0.7\textwidth]
    {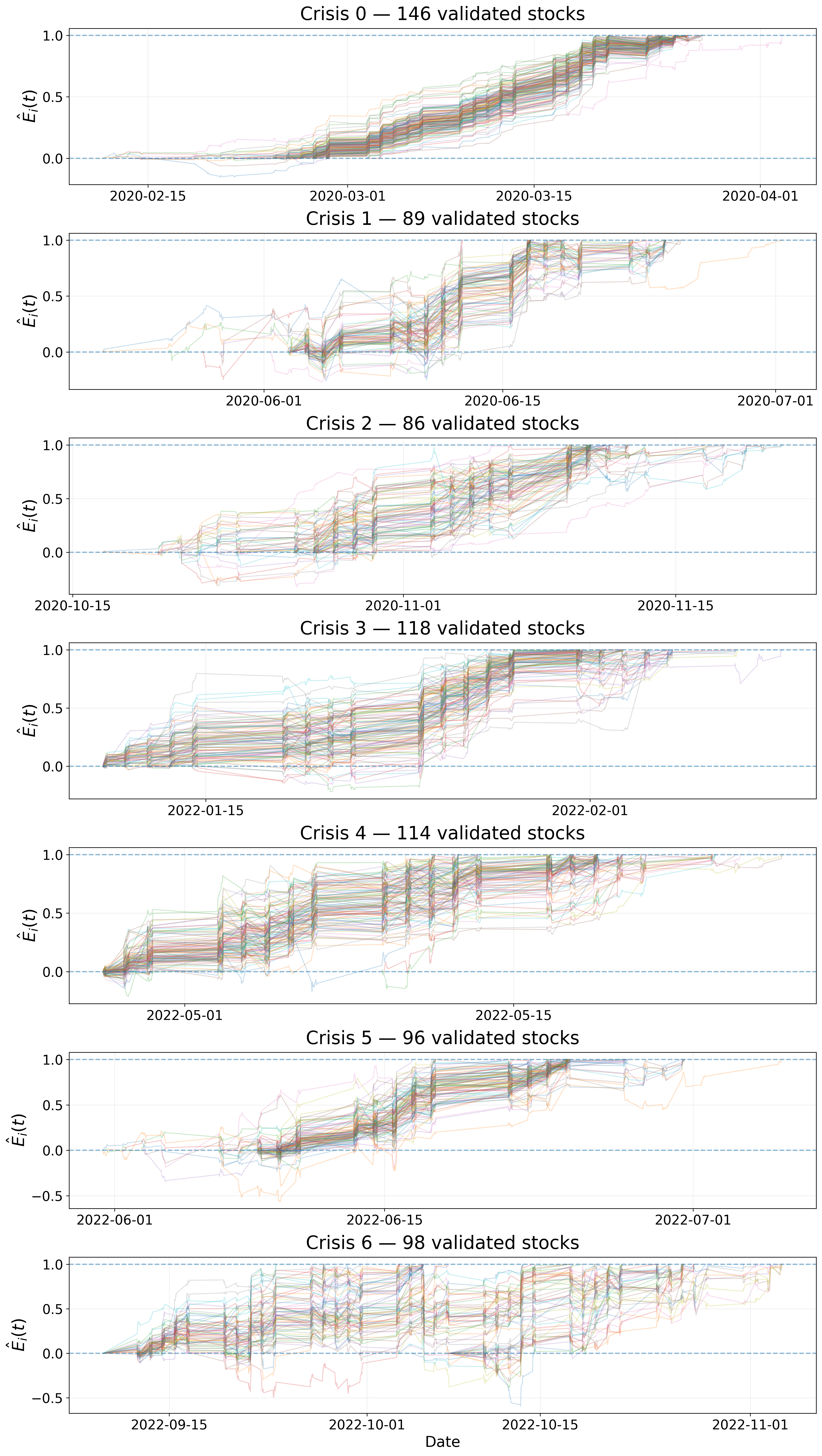}
    \caption{
    Rescaled stress trajectories $\widehat{E}_i(t)$
    of the stocks selected by the filtering procedure
    described in Sec.~\ref{sec:stock_filtering},
    for the seven identified crisis periods
    (from top to bottom).
    Each colored curve represents an individual
    stock, with the number of validated stocks
    indicated in the corresponding panel.
    }
    \label{fig:empirical_stress_trajectories}
\end{figure*}

The collective crisis periods identified in
Sec.~\ref{sec:crisis_detection} characterize episodes
of market-wide instability. However, not all stocks
necessarily exhibit the same response during these
periods. Some may experience abrupt fluctuations,
remain relatively unaffected, or display irregular
stress trajectories. Since our objective is to
investigate the progressive propagation of financial
stress using a susceptible--infected (SI) model,
we introduce a filtering procedure to
identify stocks
with a sustained increase in stress.

We first define the financial stress of stock $i$
as the moving average of the absolute logarithmic
returns,
\begin{equation}
E_i(t)
=
\frac{1}{W}
\sum_{\tau=t-W+1}^{t}
|r_i(\tau)|,
\label{eq:stock_stress}
\end{equation}
where $r_i(t)$ is the intraday logarithmic return
defined in Eq.~\eqref{eq:log_returns}, and $W$
is the smoothing window. Here, we consider
$W=130$ observations, corresponding to ten
trading days. This observable provides a
non-negative measure of the magnitude of price
fluctuations while reducing short-term noise.

For each crisis $c$, defined over the interval
$[t_c^{\mathrm{start}},t_c^{\mathrm{end}}]$,
we identify stocks whose stress evolves from a
level close to its typical value toward a
significantly elevated maximum. To account for
possible differences between the onset of
individual stock responses and the beginning
of collective instability, we search for
candidate initial times within a window of
ten trading days around the crisis onset.

The reference stress level of each stock is
defined as its temporal mean over the calendar
year containing the beginning of the crisis,
\begin{equation}
E_i^{\mathrm{base}}
=
\left\langle E_i(t)\right\rangle_{
t\in\mathcal{Y}_c},
\label{eq:stress_baseline}
\end{equation}
where $\mathcal{Y}_c$ denotes the corresponding
calendar year.

A candidate initial time $t_{0,i}$ is retained
only if the stress remains sufficiently close
to this reference level:
\begin{equation}
\frac{
|E_i(t_{0,i})-E_i^{\mathrm{base}}|
}{
E_i^{\mathrm{base}}
}
\leq \delta,
\qquad
\delta=0.30.
\label{eq:baseline_condition}
\end{equation}

We then identify the maximum stress $E_i^{\max}$
within the observation interval extending from
the earliest candidate initial time to ten
trading days after the end of the crisis.
To retain only substantial stress increases,
we require
\begin{equation}
E_i^{\max}
>
Q_{0.85}[E_i],
\label{eq:stress_quantile}
\end{equation}
where $Q_{0.85}[E_i]$ denotes the 85th percentile
of the stock's stress distribution over the
complete observation period.

In addition, we impose a minimum growth duration
of ten trading days between the candidate initial
time and the stress maximum and a temporal correlation criterion. These conditions
exclude short-lived fluctuations that do not
exhibit a sufficiently extended growth phase.

The temporal correlation criterion over the interval
$[t_{0,i},t_{\max,i}]$ is:
\begin{equation}
\rho_i^{\mathrm{S}}
=
\mathrm{corr}_{\mathrm{Spearman}}
\left(
t,E_i(t)
\right)_
{t\in[t_{0,i},t_{\max,i}]}.
\label{eq:stress_monotonicity}
\end{equation}

We retain trajectories satisfying
\begin{equation}
\rho_i^{\mathrm{S}}\geq 0.90.
\label{eq:stress_trend_condition}
\end{equation}
This criterion favors, approximately
monotonic increases in stress while allowing
for local fluctuations in the empirical
trajectories.

Finally, to refine the identification of the
initial time, we examine the forward increase
in stress over two trading days:
\begin{equation}
G_i(t)
=
\frac{
E_i(t+\Delta T)-E_i(t)
}{
E_i^{\mathrm{base}}
},
\qquad
\Delta T=2\ \mathrm{trading\ days}.
\label{eq:stress_onset_growth}
\end{equation}

Among the candidate initial times satisfying
Eqs.~\eqref{eq:baseline_condition}--%
\eqref{eq:stress_trend_condition},
we select the earliest time for which
$G_i(t)\geq 0.05$. If no candidate satisfies
this additional condition, we retain the
latest candidate satisfying the previous
selection criteria.

For each validated stock, the resulting
interval $[t_{0,i},t_{\max,i}]$ defines the
empirical growth phase of financial stress.
The trajectory is truncated at its maximum,
since the subsequent relaxation is not
described by the SI dynamics considered
in this study.

The number of stocks exhibiting progressive
stress growth varies considerably between
crises, reflecting the heterogeneous response
of individual assets to collective market
instability.

Applying the filtering procedure to the seven
collective crisis periods, we identify between
86 and 146 stocks exhibiting progressive stress
growth.

Figure~\ref{fig:empirical_stress_trajectories}
shows the corresponding empirical stress trajectories
for each crisis. To compare stocks with different
baseline stress levels and fluctuation amplitudes,
we rescale their trajectories according to
\begin{equation}
\widehat{E}_i(t)
=
\frac{E_i(t)-E_i(t_{0,i})}
{E_i(t_{\max,i})-E_i(t_{0,i})},
\label{eq:normalized_stress}
\end{equation}
such that $\widehat{E}_i(t_{0,i})=0$ and
$\widehat{E}_i(t_{\max,i})=1$.

Despite differences in their onset times and
growth rates, the selected stocks exhibit a
common pattern of progressive stress accumulation.
The trajectories also display substantial
heterogeneity in their temporal evolution,
reflecting differences in the timing and
intensity of individual stock responses.
These empirical trajectories provide the basis
for investigating whether a microscopic SI
model can reproduce the observed growth of
financial stress across different crises.

Importantly, this selection procedure does
not assume that the observed trajectories
are generated by an SI process. Rather,
it identifies empirical stress-growth
patterns that can subsequently be compared
quantitatively with the predictions of the
microscopic SI model.

\subsection{Collective activation of financial stress}
\label{subsec:collective_activation}

Having identified the periods of collective financial instability
and selected the stocks exhibiting a progressive increase in
financial stress, we first investigate whether their activation
follows a common macroscopic dynamical law. In particular,
we examine whether the cumulative number of activated stocks
can be described by the logistic growth characteristic of
a homogeneous susceptible--infected (SI) model.

For each crisis $c$, we define the cumulative fraction of
activated stocks as
\begin{equation}
F_c(t)
=
\frac{1}{N_{\mathrm{tot}}}
\sum_{i\in\mathcal{S}_c}
\Theta(t-t_{0,i}),
\label{eq:cumulative_activation}
\end{equation}
where $\mathcal{S}_c$ denotes the set of validated stocks,
$t_{0,i}$ is the empirically identified onset time of stock
$i$, $\Theta$ is the Heaviside step function, and
$N_{\mathrm{tot}}$ is the total number of stocks in the dataset.

To compare the temporal evolution across crises, we introduce
a relative time coordinate centered on the mean empirical
activation time,
\begin{equation}
\tau
=
t-\langle t_0\rangle_c,
\qquad
\langle t_0\rangle_c
=
\frac{1}{N_c}
\sum_{i\in\mathcal{S}_c}t_{0,i},
\label{eq:relative_activation_time}
\end{equation}
where $N_c=|\mathcal{S}_c|$ is the number of validated stocks
in crisis $c$. Time differences are expressed in trading days,
with 13 observations corresponding to one trading day.
Consequently, $\tau=0$ corresponds to the mean activation
time, allowing individual stocks to activate before or after
this reference point.

We compare the empirical cumulative activation curves with
the logistic equation
\begin{equation}
\frac{dF_c}{d\tau}
=
\beta_c F_c
\left(
1-\frac{F_c}{K_c}
\right),
\label{eq:collective_SI}
\end{equation}
whose solution can be written as
\begin{equation}
F_c^{\mathrm{SI}}(\tau)
=
\frac{K_c}
{1+\exp[-\beta_c(\tau-\tau_{1/2,c})]},
\label{eq:collective_SI_solution}
\end{equation}
where $\beta_c$ is the effective collective growth rate,
$\tau_{1/2,c}$ is the time at which half of the saturation
level is reached, and
\begin{equation}
K_c=\frac{N_c}{N_{\mathrm{tot}}}
\label{eq:collective_saturation}
\end{equation}
is fixed by the observed fraction of validated stocks.

For each crisis, the parameters $\beta_c$ and
$\tau_{1/2,c}$ are estimated by minimizing the mean squared
deviation between the empirical and theoretical cumulative
activation curves over the common interval
$\tau\in[-5,5]$ trading days. Fixing $K_c$ ensures that
the fitted model reproduces the observed saturation level
without introducing an additional free parameter.

\begin{figure}[t]
    \centering
    \includegraphics[width=\linewidth]
    {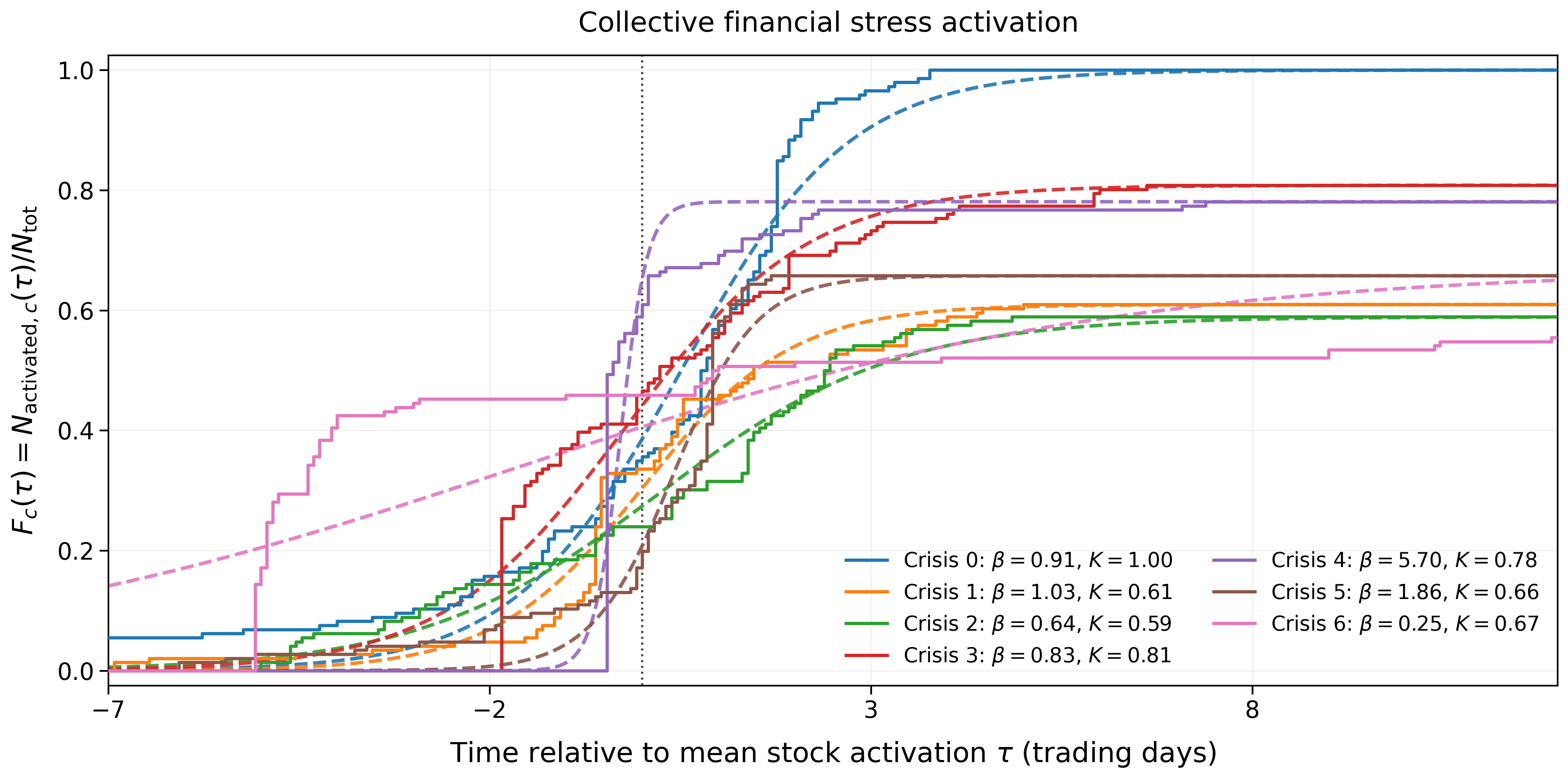}
    \caption{
    Solid lines represent the empirical cumulative fraction
    of activated stocks,
    $F_c(\tau)=N_{\mathrm{activated},c}(\tau)/N_{\mathrm{tot}}$,
    while dashed lines show the corresponding logistic SI
    fits obtained from Eq.~\eqref{eq:collective_SI_solution}.
    Time is measured in trading days relative to the mean
    empirical stock activation time for each crisis
    ($\tau=0$).
    The saturation fraction
    $K_c=N_c/N_{\mathrm{tot}}$ is fixed by the empirical
    number of validated stocks, while the growth rate
    $\beta_c$ and the half-activation time
    $\tau_{1/2,c}$ are fitted over the interval
    $\tau\in[-5,5]$ trading days.
    }
    \label{fig:collective_SI}
\end{figure}

Figure~\ref{fig:collective_SI} compares the empirical
cumulative activation curves with their corresponding
logistic fits for the seven identified crises. Despite
substantial differences in their temporal evolution and
final activation fractions, the curves exhibit a broadly
sigmoidal increase toward saturation. The logistic model
provides a good overall description for six crises,
with coefficients of determination ranging from
$R^2=0.987$ to $0.992$. The remaining crisis
($c=6$) exhibits a lower agreement, with $R^2=0.814$.

Nevertheless, several systematic deviations from logistic
growth can be observed. In particular, crisis~4 exhibits
an abrupt activation of a large fraction of stocks over
a short time interval, followed by a slower approach to
saturation. More importantly, crisis~6 displays a qualitatively
different activation pattern, characterized by two distinct
waves of stress activation separated by an extended period
of relatively weak growth. This behavior is also apparent
in the individual rescaled stress trajectories, which suggest
a bimodal distribution of stock activation times. Such a
temporal organization cannot be adequately captured by a
single sigmoid and provides a plausible explanation for the
lower coefficient of determination obtained for this crisis. These deviations can suggest that collective stress activation
cannot always be characterized by a single homogeneous
growth timescale. Indeed, the empirical cumulative fraction
$F_c(\tau)$ is directly related to the distribution of
individual stock activation times, which may reflect
heterogeneous exposures, different response times, or
successive waves of financial stress. Moreover, the observation of approximately logistic
growth does not, by itself, establish the existence of
an underlying SI contagion mechanism. The cumulative
activation curves are constructed from stocks selected
for their progressive increase in stress, and their
sigmoidal appearance may partly reflect the distribution
of the empirically identified onset times.

These observations motivate moving beyond a purely
macroscopic description toward a microscopic model that
explicitly accounts for the interactions between individual
stocks. In the following subsection, we therefore
introduce in sec.\ref{sec:effective_network_SI} a network-based SI model in which the evolution
of each stock's stress level depends on the activation
of its neighbors through an empirically constructed
effective interaction matrix. This approach allows us
to investigate whether the observed collective dynamics
can emerge from a common transmission mechanism operating
on a heterogeneous financial network.

\subsection{From financial stress to empirical infection probabilities}
\label{subsec:empirical_infection}

To investigate the microscopic dynamics underlying
this collective contagion, we now introduce an empirical infection
probability $\xi_i^{\mathrm{emp}}(t)$. This quantity provides the
connection between the observed financial stress and the
microscopic susceptible--infected (SI) model introduced in
the following subsection.

\paragraph{Mapping from financial stress to infection probability.}

To connect the observed financial stress with the microscopic
SI description, we construct an empirical infection probability
$\xi_i^{\mathrm{emp}}(t)$ from the stress observable $E_i(t)$
introduced in Eq.~(7). Rather than prescribing a functional
relationship between stress and infection, we infer this mapping
by comparing the distributions of stress observed during
contagion and non-contagion episodes.

We identify stress stocks during non-contagion periods ranging from January 1, 2021, to January 1, 2022,
using the same filtering criteria as those employed to
select validated stock trajectories during crisis periods,
including the minimum growth duration and the temporal
correlation criterion.

For each stock $i$, we define a reference stress level
$b_i$ as the temporal average of $E_i(t)$ over all available observations, rather than only the
identified non-contagion episodes.
\begin{equation}
b_i =
\left\langle E_i(t)\right\rangle_{\mathrm{ref}},
\label{eq:reference_stress}
\end{equation}

We then introduce the dimensionless stress variable
\begin{equation}
z_i(t)
=
\frac{E_i(t)-b_i}{b_i},
\label{eq:rescaled_stress}
\end{equation}
which measures the relative deviation of the stock's
stress from its reference level. This normalization
allows observations from different stocks to be
compared despite differences in their characteristic
volatility.

For each crisis $c$, we construct two empirical samples.
The contagion sample consists of the stress observations
recorded between the onset time $t_{0,i}$ and the
maximum-stress time $t_{\max,i}$ for the validated
stocks. The non-contagion sample consists of observations
from the non-contagion episodes identified for the same stocks.
Only stocks represented in both samples are retained,
ensuring that the comparison is not driven by differences
in stock composition.

To avoid over-representing stocks with longer trajectories
or more observations, we introduce statistical weights.
Each stock contributes equally to its class, with its
weight distributed equally among its episodes and then
among the observations within each episode. For a stock
$i$ with $M_i$ episodes, the weight of observation $t$
belonging to episode $e$ is proportional to
\begin{equation}
w_{i,e,t}
=
\frac{1}{M_i\,n_{i,e}},
\label{eq:sample_weights}
\end{equation}
where $n_{i,e}$ is the number of observations in that
episode. The weights are subsequently normalized so
that the contagion and non-contagion classes each
contribute one half of the total statistical weight.

We associate a binary indicator $C$ with these two
classes, assigning $C=1$ to observations belonging
to contagion episodes and $C=0$ to observations
belonging to non-contagion episodes.

The objective is to establish a continuous mapping
between normalized financial stress $z$ and the
probability that an observation belongs to the
contagion class. To this end, we use the weighted
empirical observations from both classes to estimate
the conditional probabilities
$P_c(C=1\mid z)$ and $P_c(C=0\mid z)$.
The former characterizes the association between
financial stress and contagion, while the latter
provides the complementary information from
non-contagion episodes. Both are used jointly to
constrain the mapping, rather than fitting the
contagion observations alone.

We model the contagion probability using a
monotonically increasing logistic function
$g_c(z)$, based on an integrated B-spline
(I-spline) representation:
\begin{equation}
g_c(z)
=
\frac{1}{
1+\exp[-\eta_c(z)]
},
\label{eq:monotonic_probability}
\end{equation}
where
\begin{equation}
\eta_c(z)
=
a_c+
\sum_{k=1}^{M}
\gamma_{c,k} I_k(z),
\qquad
\gamma_{c,k}\geq 0.
\label{eq:ispline_model}
\end{equation}
Here, $I_k(z)$ are monotonically increasing
I-spline basis functions, and the non-negativity
constraints on $\gamma_{c,k}$ ensure that
$g_c(z)$ is non-decreasing.

The spline basis is constructed from cubic
B-splines with five internal knots positioned
according to quantiles of the empirical stress
distribution. The model parameters are inferred
by minimizing the weighted binary cross-entropy,
supplemented by a regularization term:
\begin{equation}
\begin{aligned}
\mathcal{L}_c
={}&
-\sum_n w_n
\left[
C_n\log g_c(z_n)
+
(1-C_n)\log(1-g_c(z_n))
\right]
\\
&+
\lambda
\sum_{k=1}^{M-1}
(\gamma_{c,k+1}-\gamma_{c,k})^2,
\end{aligned}
\label{eq:monotonic_spline_loss}
\end{equation}
with $\lambda=0.01$.

In this optimization, observations from the
contagion class ($C=1$) favor larger values
of $g_c(z)$, whereas observations from the
non-contagion class ($C=0$) favor smaller
values. Their relative contributions are
controlled by the statistical weights defined
in Eq.~\eqref{eq:sample_weights}.
Consequently, the fitted function incorporates
information from both empirical distributions:
$g_c(z)$ estimates $P_c(C=1\mid z)$, while
$1-g_c(z)$ estimates $P_c(C=0\mid z)$.

The resulting mapping is continuous, bounded
between zero and one, and specific to each crisis.
We use the contagion-class probability as an
empirical proxy for the infection probability
of stock $i$ during crisis $c$:
\begin{equation}
\xi_i^{\mathrm{emp}}(t)
=
g_c\!\left(
\frac{E_i(t)-b_i}{b_i}
\right).
\label{eq:empirical_infection_mapping}
\end{equation}

It is important to emphasize that
$\xi_i^{\mathrm{emp}}(t)$ is not a directly observed
infection probability. Rather, it represents
a data-driven proxy for financial stress activation,
obtained from the statistical association between
normalized stress and the empirical classes defined
above. The SI framework is therefore used as an
effective dynamical description of the evolution
of financial stress, rather than as a direct
identification of causal transmission events
between stocks.

\begin{figure}[t]
    \centering
    \includegraphics[width=\linewidth]
    {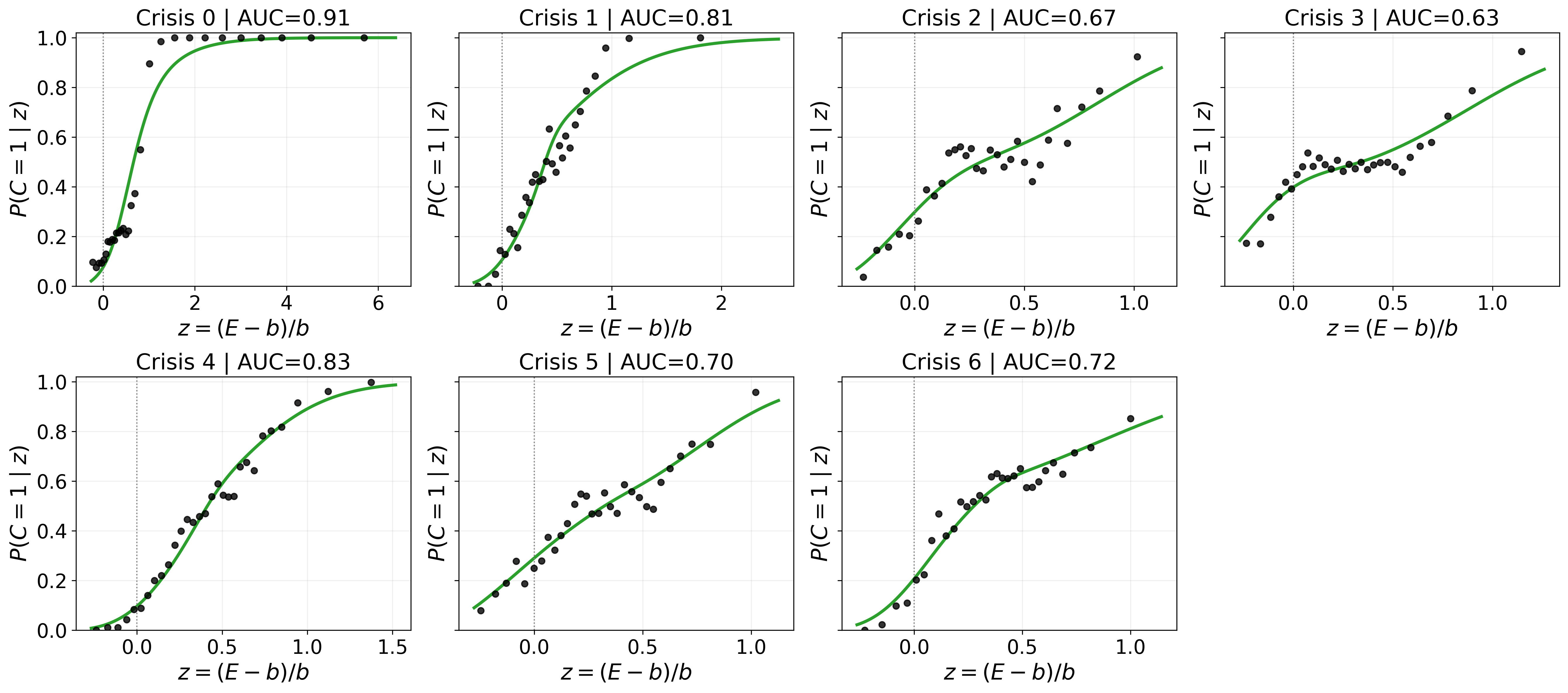}
    \caption{Empirical mapping between normalized financial
    stress and infection probability.
    Black symbols represent binned empirical estimates
    of $P_c(C=1\mid z)$ obtained from the weighted
    contagion and non-contagion observations.
    Green curves represent the logistic mappings $g_c(z)$ Eq.\ref{eq:monotonic_probability}.
    }
    \label{fig:stress_infection_mapping}
\end{figure}

Figure~\ref{fig:stress_infection_mapping} shows the
empirical conditional probabilities and their fitted
monotonic mappings for the seven crises.
The mappings exhibit a positive relationship between
normalized stress and the probability of belonging
to the contagion class, although their shapes differ
across crises.

To quantify the ability of the normalized financial
stress observable to discriminate between contagion
and non-contagion observations, we compute the area
under the receiver operating characteristic curve
(AUC) using the statistical weights defined in
Eq.~(22). The AUC measures the probability that
a randomly selected contagion observation exhibits
a higher normalized stress level than a randomly
selected non-contagion observation, with ties
counted as half.

Across the seven crises, the AUC ranges from
$0.63$ to $0.91$. Crises~0, 1, and 4 exhibit
the strongest discrimination between the two
classes, whereas the remaining crises display
weaker discrimination. These results indicate
that the normalized financial stress observable
provides a relevant, although imperfect, indicator
of financial stress activation.

\paragraph{Selection of representative stock trajectories.}

The initial filtering procedure identifies stocks exhibiting
a sustained increase in financial stress during each crisis.
However, these trajectories may differ substantially in
their onset and peak times, introducing temporal
heterogeneity that can complicate the inference of
microscopic contagion dynamics.

To obtain a more temporally coherent sample, we apply
an additional selection criterion based on the onset
and peak times of the validated trajectories. For each
crisis $c$, we first compute the mean onset time
$\langle t_0\rangle_c$ and mean peak time
$\langle t_{\max}\rangle_c$ across all initially
validated stocks. We then retain stocks satisfying
\begin{equation}
\begin{aligned}
|t_{0,i}-\langle t_0\rangle_c| &\leq 5,\\
|t_{\max,i}-\langle t_{\max}\rangle_c| &\leq 5,
\end{aligned}
\label{eq:stock_temporal_selection}
\end{equation}
where times are expressed in trading days.

This additional filtering excludes stocks with unusually
early or late stress activation or peak times, thereby
reducing temporal heterogeneity within each crisis.
Importantly, the selection is based exclusively on
empirical timing information and is performed independently
of the subsequent SI model fitting.

The resulting subsets contain 136, 85, 78, 112, 110, 90,
and 17 stocks for crises 0 through 6, respectively.
For the first six crises, the temporal selection retains
more than 90\% of the initially validated stocks,
indicating a relatively coherent temporal organization
of stress activation and peak times. In contrast, a
substantially smaller fraction of stocks is retained
for crisis~6, reflecting a greater temporal heterogeneity
of individual stress trajectories. The empirical infection probabilities exhibit transitions from low to high activation levels, with
differences between crises in the rate and synchronization
of individual stock activation.

\begin{figure}[!t]
    \centering
    \includegraphics[width=0.7\linewidth]
    {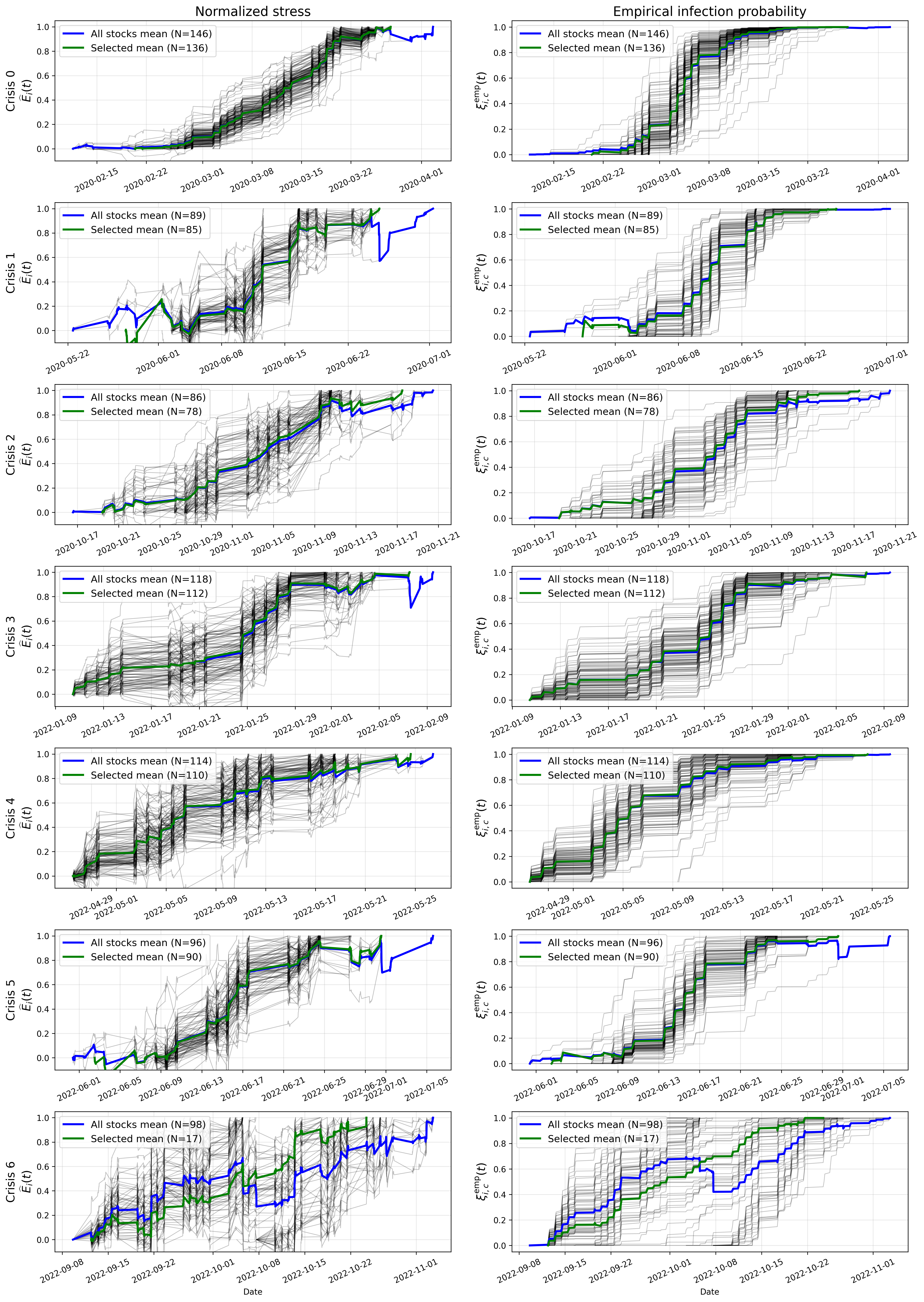}
    \caption{
    Left panels: individual normalized financial stress
    trajectories $\hat{E}_i(t)$ (gray), with the mean
    over all initially validated stocks (blue) and
    the mean over the selected subset (green).
    Right panels: corresponding empirical infection
    probabilities $\xi_i^{\mathrm{emp}}(t)$ obtained
    from Eq.~\eqref{eq:empirical_infection_mapping},
    using the same color convention.
    }
    \label{fig:stress_infection_dynamics}
\end{figure}

Figure~\ref{fig:stress_infection_dynamics} illustrates
the effect of this additional selection on the temporal
evolution of financial stress and empirical infection
probabilities. For each crisis, the left panels show
the normalized stress trajectories of individual stocks,
together with the population averages computed over
all initially validated stocks and the selected subset.
The right panels display the corresponding empirical
infection probabilities obtained from
Eq.~\eqref{eq:empirical_infection_mapping}.

Crisis~6 constitutes a notable exception, as only
17 out of 98 validated stocks satisfy the temporal
selection criteria. As previously observed in the
rescaled stress trajectories and in the cumulative
activation fraction $F_c(\tau)$, this crisis exhibits
two distinct activation waves, the first occurring
in September and the second in October 2022.
This temporal organization suggests a bimodal
distribution of individual stock activation times,
rather than a single coherent contagion episode.
Consequently, a selection criterion centered on the
mean activation and peak times is less appropriate
for this crisis, as these averages may not be
representative of either activation wave.
This also explains the substantial reduction in the
number of retained stocks and provides further insight
into the deviations from logistic growth observed at
the macroscopic level. The microscopic analysis of
this crisis should therefore be interpreted with
particular caution, both because of the limited
sample size and because of the underlying temporal
heterogeneity of the contagion process.

For each retained stock, the empirical infection
trajectory $\xi_i^{\mathrm{emp}}(t)$, together with
its onset time $t_{0,i}$, provides the observations
used to investigate microscopic contagion dynamics.
We next examine whether these individual trajectories
can be reproduced by a common transmission mechanism
acting through an empirically constructed financial
interaction network.

\section{Microscopic contagion dynamics} 
\label{sec:effective_network_SI}

To investigate the propagation of financial stress at the
microscopic level, we model the dynamics of individual stocks
using a susceptible--infected (SI) process, following
the approach of Harush and Barzel~\cite{Harush2017}, but defined on an
empirically constructed interaction network. In this framework, financial contagion is modeled as the
transmission of financial risk or stress between interconnected
stocks, whereby an infected stock can transmit stress to its
susceptible neighbors through the financial interaction network.
The propagation of stress is mediated by the empirical network between
stocks (fixed in time), while the transmission dynamics are governed by a common
rate parameter.

\subsection{Construction of the baseline interaction network.}

We start with a static financial interaction network
from the Pearson correlations between intraday
logarithmic returns computed over the entire
observation period. The resulting correlation
matrix $C_{ij}$ quantifies the statistical
dependence between stocks $i$ and $j$.

Following the approach of
Refs.~\cite{boginski2005statistical,xu2018efficient,achitouv2025dynamical,achitouv2025inferring}),
we apply the threshold method to remove spurious correlations. The threshold
$\theta=0.5$ is selected based on the resulting
degree distribution, which exhibits a broad,
approximately power-law-like behavior.

Therefore, the adjacency
matrix is defined as 
\begin{equation}
{A}_{ij}=
\begin{cases}
|C_{ij}|, &
i\neq j \text{ and } |C_{ij}|\geq\theta,\\
0, & \text{otherwise}.
\end{cases}
\label{eq:filtered_network}
\end{equation}

That we normalized to $A_{ij}\rightarrow A_{ij}/\rho$ with $\rho =max(|\rm {eigenvalues}|)$. The resulting network consists of 147 stocks
and 1672 edges, with a mean degree of 22.75
and a density of 0.156.

This baseline adjacency matrix $A_{ij}$ is kept fixed
throughout the microscopic SI dynamics. Since correlations do not
establish causal relationships, the resulting
network is interpreted as a proxy for potential
financial risk-transmission pathways rather
than a direct measure of financial exposure.
This matrix constitutes the baseline interaction
network, from which the effective interaction
matrix governing the SI dynamics is subsequently
constructed in
sec~\ref{par:effective_network}.

More generally, the proposed framework could also
be applied to an asymmetric interaction matrix
constructed from directed causal influence
relationships, using approaches similar to
those developed in Ref.~\cite{Achitouv_2025},
thereby accounting for the directionality of
potential financial stress transmission.

\subsection{Network dynamics}
\label{subsec:theoretical_model}

Complex systems are characterized by a large number of
interacting components whose collective behavior emerges
from their microscopic interactions. Such systems are
naturally represented as networks, where nodes describe
individual components and links encode their interactions.
However, network topology alone is insufficient to
characterize the propagation of perturbations throughout
a system. As emphasized by Harush and
Barzel~\cite{Harush2017}, the resulting dynamical
patterns depend on the interplay between network
structure and the nonlinear interaction mechanisms
governing the evolution of individual nodes.

A general description of network-based dynamics can
be written as~\cite{Barzel2013,Harush2017}
\begin{equation}
\frac{dx_i}{dt}
=
M_0(x_i)
+
\sum_j A_{ij}M_1(x_i)M_2(x_j),
\label{eq:general_network_dynamics}
\end{equation}
where $x_i(t)$ represents the dynamical state of
node $i$, $A_{ij}$ denotes the weighted interaction
network, and the functions $M_0$, $M_1$, and $M_2$
characterize the microscopic dynamics. The first
term describes the intrinsic evolution of each node,
while the second captures the influence of its
interacting neighbors.

An important example of this general framework is
epidemic spreading on complex networks, where
the evolution of individual states is driven by
transmission processes between connected
nodes~\cite{Barthelemy2004,Barthelemy2005}.
In the susceptible--infected--susceptible (SIS)
model, each node can alternate between two states:
susceptible (S) and infected (I). Susceptible nodes
may become infected through interactions with
infected neighbors, while infected nodes recover
at a finite rate and return to the susceptible state.

At the level of marginal infection probabilities,
the standard network mean-field approximation
of the SIS dynamics takes the form
\begin{equation}
\frac{d\xi_i}{dt}
=
-\mu\xi_i
+
\beta(1-\xi_i)
\sum_j A_{ij}\xi_j,
\label{eq:SIS_network}
\end{equation}
where $\xi_i(t)$ denotes the probability that
node $i$ is infected, $\mu$ is the recovery rate,
and $\beta$ is the transmission coefficient.
The first term accounts for recovery, whereas
the second describes the infection of susceptible
nodes through their infected neighbors.
This nonlinear interaction structure corresponds
to the epidemic dynamics considered by
Harush and Barzel~\cite{Harush2017}.

In financial markets, network-based approaches have been employed to investigate the propagation of financial
risk and systemic shocks between interconnected
institutions and assets~\cite{Gai2010,Battiston2012,
Bozhidarova2024}. In particular, epidemic-inspired models
have been applied to stock-market networks to describe
the transmission of financial stress between
companies~\cite{Bozhidarova2024}. In our case, financial contagion is
interpreted as a transmission process in which
stocks experiencing elevated financial stress
contribute to the activation of other stocks
through their interactions. The interaction network
specifies potential transmission pathways, while
the microscopic dynamics determine how financial
stress propagates along these connections.

Here, we focus on the growth phase of financial
stress during identified crisis episodes.
We therefore consider the susceptible--infected
(SI) limit of the epidemic framework ($\mu=0$).
This approximation describes the accumulation
of infection during the propagation phase,
without attempting to capture the subsequent
relaxation of financial stress.

Although the SI dynamics can be obtained directly
from Eq.~\eqref{eq:SIS_network} by setting $\mu=0$,
this equation already relies on a mean-field
approximation. To clarify the microscopic
assumptions underlying our model, we first
formulate contagion as a stochastic process
on the financial network. This formulation
allows us to derive the evolution of individual
infection probabilities, identify the role
of correlations between stocks, and establish
the mean-field approximation leading to the
deterministic SI equations used in our analysis.

\paragraph{Stochastic SI dynamics and master equation.}

We consider a system of $N$ interacting stocks,
whose infection states evolve through stochastic
transmission events on a weighted interaction
network. Each stock is characterized by a binary
variable $X_i(t)\in\{0,1\}$, where $X_i=0$
denotes the susceptible state and $X_i=1$
the infected state. The complete microscopic
configuration is given by
$\mathbf{X}(t)=(X_1(t),\ldots,X_N(t))$.

We model financial contagion as a continuous-time
Markov process. A susceptible stock becomes
infected through its interactions with infected
neighbors, with contributions assumed additive
and proportional to the effective interaction
weights. The corresponding transition rate is
\begin{equation}
w_i(\mathbf{X},t)
=
\beta[1-X_i(t)]
\sum_j A_{ij}^{\mathrm{eff}}X_j(t),
\label{eq:SI_transition_rate}
\end{equation}
where $\beta$ controls the transmission rate
and $A_{ij}^{\mathrm{eff}}$ denotes the effective
interaction matrix. The factor $1-X_i$ ensures
that infection transitions occur only for
susceptible stocks.

The stochastic dynamics are fully characterized
by the probability $P(\mathbf{X},t)$ of observing
configuration $\mathbf{X}$ at time $t$.
Its temporal evolution obeys the continuous-time
master equation
\begin{equation}
\begin{aligned}
\frac{dP(\mathbf{X},t)}{dt}
={}&
\sum_{i:X_i=1}
w_i(\mathbf{X}^{i-},t)
P(\mathbf{X}^{i-},t)
\\
&-
\sum_i
w_i(\mathbf{X},t)
P(\mathbf{X},t),
\end{aligned}
\label{eq:SI_master_equation}
\end{equation}
where $\mathbf{X}^{i-}$ is the configuration
obtained by setting $X_i=0$, leaving all other
states unchanged.

The master equation describes the evolution
of the probability distribution over all
possible microscopic configurations through
a balance of probability fluxes. The gain term
accounts for transitions into configuration
$\mathbf{X}$ resulting from the infection
of a susceptible stock, whereas the loss
term describes transitions from $\mathbf{X}$
toward configurations containing an additional
infected stock. In the absence of recovery,
these transitions are irreversible.

Although this equation provides a complete
stochastic description, it involves the
probabilities of $2^N$ configurations, making
its direct solution impractical for large
financial networks. We therefore introduce
the marginal infection probability
\begin{equation}
\xi_i(t)
=
\langle X_i(t)\rangle
=
\sum_{\mathbf{X}}X_iP(\mathbf{X},t).
\label{eq:SI_marginal_probability}
\end{equation}

Taking the time derivative and using the
master equation yields the exact evolution
equation
\begin{equation}
\frac{d\xi_i}{dt}
=
\beta\sum_j A_{ij}^{\mathrm{eff}}
\left\langle(1-X_i)X_j\right\rangle.
\label{eq:SI_exact_marginal}
\end{equation}

The exact marginal dynamics depend on joint
infection probabilities, reflecting the
statistical correlations generated by
transmission events between neighboring stocks.
Consequently, the equations governing individual
infection probabilities are not closed.

To obtain a tractable description, we adopt
a first-order mean-field approximation,
neglecting correlations between the infection
states of distinct stocks:
\begin{equation}
\langle X_iX_j\rangle
\approx
\langle X_i\rangle\langle X_j\rangle
=
\xi_i\xi_j,
\qquad i\neq j.
\label{eq:SI_mean_field_closure}
\end{equation}

The resulting network-based SI dynamics are
\begin{equation}
\frac{d\xi_i}{dt}
=
\beta[1-\xi_i(t)]
\sum_j A_{ij}^{\mathrm{eff}}\xi_j(t).
\label{eq:SI_mean_field}
\end{equation}

Equation~\eqref{eq:SI_mean_field} provides a
deterministic description of the evolution
of individual infection probabilities.
The nonlinear factor $1-\xi_i$ accounts for
the decreasing susceptibility of an
increasingly infected stock, while the
network interaction term captures the
combined influence of its infected neighbors.

This framework allows us to investigate whether
the observed propagation of financial stress
can be described by local transmission
mechanisms operating on an empirical financial
interaction network.

\section{Effective-Network Susceptible--Infected (EN-SI) model}
\label{par:effective_network}

The baseline interaction network is constructed
from empirical correlations between stock returns.
Although these correlations capture statistical
dependencies between stocks, they do not necessarily
represent the actual pathways or strengths through
which financial stress propagates. In particular,
the interaction network governing contagion is
not directly observable, and there is no a priori
reason to assume that correlation weights directly
correspond to effective transmission strengths.

To address this limitation, we introduce the
Effective-Network Susceptible--Infected (EN-SI)
model, a data-driven framework that jointly
calibrates the effective interaction network
and the transmission dynamics of financial
stress from empirical observations. Rather than
inferring each interaction independently, which
would require a large number of parameters,
we introduce a parsimonious parametrization
of the baseline correlation network that accounts
for differences in the total interaction strength
of individual stocks.

Specifically, we define the effective interaction
matrix as
\begin{equation}
A_{ij}^{\mathrm{eff}}(\alpha)
=
\frac{A_{ij}}{s_i^\alpha},
\qquad
s_i=\sum_j A_{ij},
\label{eq:effective_adjacency_alpha}
\end{equation}
where $s_i$ denotes the weighted degree (strength)
of stock $i$, and $\alpha$ is a normalization
exponent controlling how the effective incoming
interactions depend on its total network strength.
For isolated stocks ($s_i=0$), the corresponding
row of the effective matrix is set to zero.
Thus, $\alpha$ controls how the overall influence
of neighboring stocks scales with the strength
of the receiving stock.

Two reference cases provide a useful interpretation.
For $\alpha=0$, the original weighted adjacency
matrix is recovered,
$A_{ij}^{\mathrm{eff}}=A_{ij}$, and contagion
depends on the cumulative weighted infection
level of neighboring stocks. For $\alpha=1$,
the effective matrix becomes row-normalized,
\begin{equation}
A_{ij}^{\mathrm{eff}}
=
\frac{A_{ij}}{s_i},
\label{eq:effective_adjacency}
\end{equation}
so that the total incoming interaction weight
equals unity for every non-isolated stock.
In this case, contagion depends on the weighted
average infection probability of neighboring
stocks rather than their cumulative weighted
contribution.

Substituting the effective interaction matrix
into Eq.~\eqref{eq:SI_mean_field}, we obtain
the EN-SI dynamics:
\begin{equation}
\frac{d\xi_i}{dt}
=
\beta[1-\xi_i(t)]
\frac{\sum_j A_{ij}\xi_j(t)}
{s_i^\alpha}.
\label{eq:SI_normalized}
\end{equation}
Here, $\beta$ is the global transmission
coefficient, setting the overall timescale
of contagion, while $\alpha$ controls how
the effective transmission rates depend on
the network strength of individual stocks.

Both parameters are inferred from the empirical
infection trajectories. The EN-SI model thus
provides a parsimonious approach to calibrating
an effective financial interaction network
from observed stress propagation, while
preserving the relative structure of the
baseline correlation network. This framework
allows us to investigate whether financial
contagion is governed primarily by the
cumulative exposure to infected neighbors
or by their relative contribution to each
stock's neighborhood.

\subsection{Parameter inference and numerical integration.}

For each identified crisis $c$, we consider the
empirical infection probability trajectories
$\xi_i^{\mathrm{emp}}(t)$ inferred from the
stock-level financial stress observable.
The empirical onset time $t_{0,i}^{\mathrm{emp}}$
and the time of maximum stress
$t_{\max,i}^{\mathrm{emp}}$ define the
observation interval used to evaluate the model
for each selected stock.

The coupled SI equations
[Eq.~\eqref{eq:SI_normalized}] are integrated
over the complete interaction network using a
fourth-order Runge--Kutta scheme with four
substeps per observation interval.
All stocks are initially susceptible.
Selected stocks receive an external infection
seed at a stock-specific activation time $t_{0,i}$,
with amplitude
$\xi_i^{\mathrm{seed}}
=\max(\xi_{i,\mathrm{first}}^{\mathrm{emp}},0.05)$,
where $\xi_{i,\mathrm{first}}^{\mathrm{emp}}$
denotes the first positive empirical infection
probability. Non-selected stocks receive no
external seed but may become infected through
network interactions.

For each crisis, we jointly infer the global
transmission coefficient $\beta$, the network
normalization exponent $\alpha$, and the
stock-specific activation times
$\mathbf{t}_0=\{t_{0,i}\}$.
The empirical onset times provide initial
estimates of $t_{0,i}$, which are allowed to
vary within $\pm 2$ trading days.

The parameters are estimated by minimizing
the pooled mean squared error between empirical
and simulated infection probabilities:
\begin{equation}
\mathcal{L}(\beta,\alpha,\mathbf{t}_0)
=
\frac{1}{|\Omega|}
\sum_{(i,t)\in\Omega}
\left[
\xi_i^{\mathrm{emp}}(t)
-
\xi_i^{\mathrm{SI}}
(t;\beta,\alpha,\mathbf{t}_0)
\right]^2,
\label{eq:SI_loss}
\end{equation}
where the evaluation set is defined by the
fixed empirical onset-to-peak intervals,
\begin{equation}
\Omega=
\left\{
(i,t):
t_{0,i}^{\mathrm{emp}}\leq t
\leq t_{\max,i}^{\mathrm{emp}}
\right\}.
\label{eq:SI_infection_interval}
\end{equation}

Parameter estimation follows the alternating
optimization procedure detailed in
Algorithm~\ref{alg:SI_inference}.
Starting from $(\beta,\alpha)=(1,0.5)$ and
$\mathbf{t}_0=\mathbf{t}_0^{\mathrm{emp}}$,
the global parameters $(\beta,\alpha)$ are
jointly optimized using bounded Powell
minimization, with
$\beta\in[0.001,10]$ and $\alpha\in[0,1.5]$.
The stock-specific activation times are then
updated sequentially at fixed $(\beta,\alpha)$
by minimizing the pooled loss over candidate
activation times. The global parameters are
subsequently re-optimized, and the procedure
is repeated until convergence or a maximum
of eight outer iterations (5-8).

At each evaluation, the full network dynamics
are simulated, accounting for the coupled
effects of stock activation times on the
propagation of financial stress.
The empirical evaluation intervals $\Omega$
remain fixed throughout optimization,
independently of the fitted activation times.

\begin{figure}[!htbp]
\centering

\setlength{\fboxsep}{10pt}
\setlength{\fboxrule}{0.6pt}

\fbox{%
\begin{minipage}{0.94\linewidth}

\captionof{boxedalgorithm}{Inference of SI parameters for crisis $c$}
\label{alg:SI_inference}

\hrule
\vspace{0.3cm}

\begin{algorithmic}[1]

\Require Empirical trajectories
$\xi_i^{\mathrm{emp}}(t)$,
baseline network $A$,
empirical onset times $t_{0,i}^{\mathrm{emp}}$,
and peak times $t_{\max,i}^{\mathrm{emp}}$
\Ensure Optimized parameters
$\beta^*$, $\alpha^*$, and $\mathbf{t}_0^*$

\State Compute $s_i=\sum_j A_{ij}$
\State Define
$A_{ij}^{\mathrm{eff}}(\alpha)
=A_{ij}/s_i^\alpha$
for $s_i>0$
\State Define fixed evaluation set
$\Omega=\{(i,t):
t_{0,i}^{\mathrm{emp}}\leq t
\leq t_{\max,i}^{\mathrm{emp}}\}$
\State Initialize
$\mathbf{t}_0\gets\mathbf{t}_0^{\mathrm{emp}}$
\State Initialize $(\beta,\alpha)\gets(1,0.5)$
\State Optimize $(\beta,\alpha)$ at fixed
$\mathbf{t}_0$ by minimizing $\mathcal{L}$

\For{$k=1,\ldots,5$}
    \State Store previous $(\beta,\alpha)$
    \State $n_{\mathrm{changes}}\gets 0$
    \For{each selected stock $i$}
        \State Construct candidate activation times
        $\mathcal{T}_i$ within
        $\pm 2$ trading days
        \State $t_{0,i}\gets
        \displaystyle\arg\min_{\tau\in\mathcal{T}_i}
        \mathcal{L}(\beta,\alpha,
        \mathbf{t}_0^{(i\leftarrow\tau)})$
        \State Update $n_{\mathrm{changes}}$
    \EndFor
    \State Optimize $(\beta,\alpha)$ at fixed
    $\mathbf{t}_0$ using bounded Powell minimization
    \If{$n_{\mathrm{changes}}=0$
    \textbf{and}
    $\|\Delta(\beta,\alpha)\|_\infty<10^{-5}$}
        \State \textbf{break}
    \EndIf
\EndFor

\State \Return
$\beta^*,\alpha^*,\mathbf{t}_0^*$
\end{algorithmic}
\end{minipage}%
}
\end{figure}


\subsection{Results}
\label{subsec:financial_contagion_ENSI}

\begin{figure}[!t]
    \centering
\includegraphics[width=0.6\textwidth]
{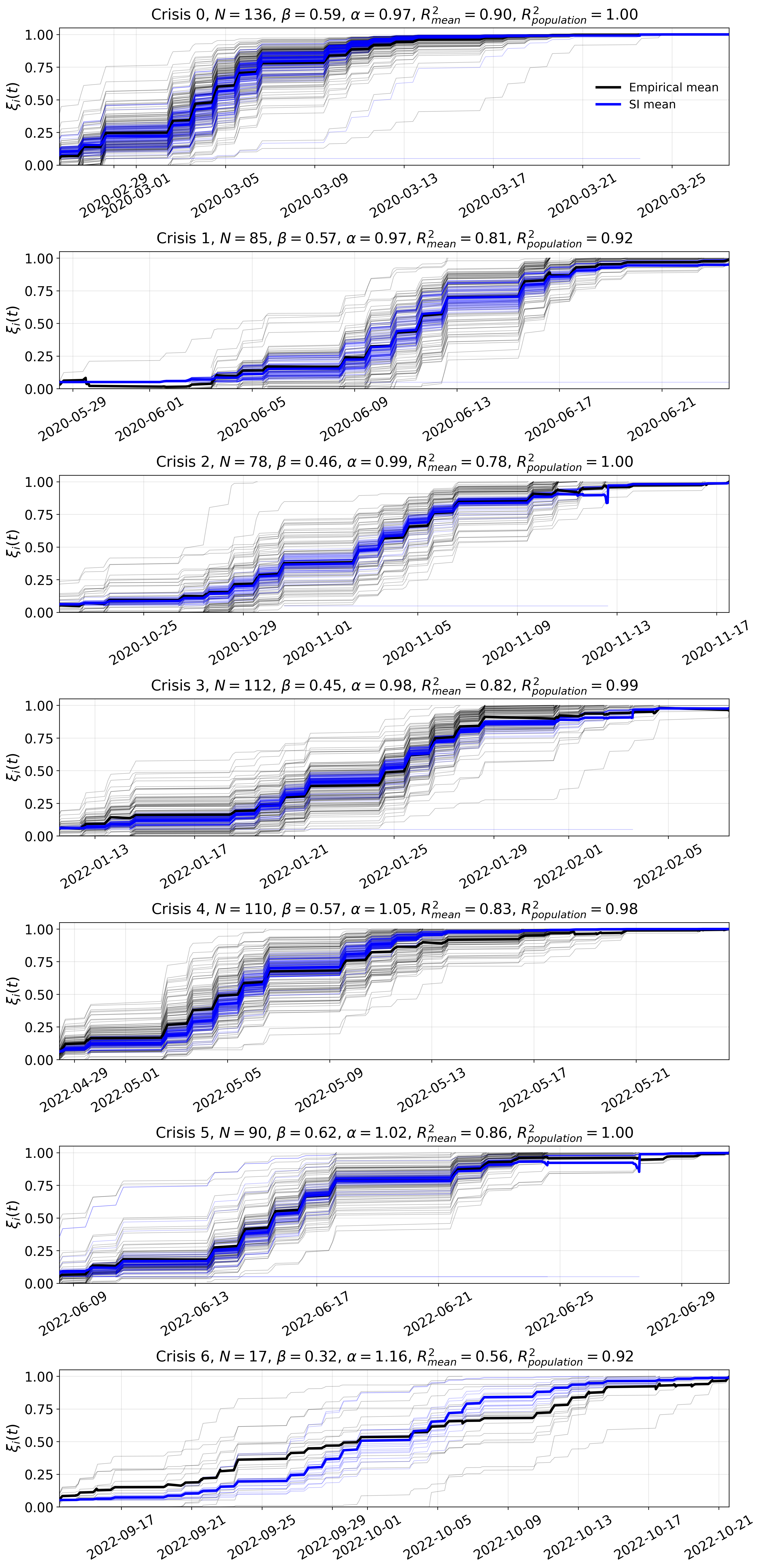}
\caption{
Empirical infection probabilities (gray) and
simulated EN-SI trajectories (blue) for individual
stocks. Thick black and blue curves represent
the empirical and simulated population means,
respectively.
}
\label{fig:SI_model2}
\end{figure}

We first investigate whether the Effective-Network
Susceptible--Infected (EN-SI) model reproduces the
observed propagation of financial stress across
individual stocks and at the collective level.
For each identified crisis, the baseline correlation
network is held fixed, while the global transmission
coefficient $\beta$, the network normalization
exponent $\alpha$, and the stock-specific activation
times $t_{0,i}$ are inferred from the empirical
infection trajectories.

\begin{table*}[t]
\centering
\caption{
Parameters inferred for the EN-SI model and
goodness-of-fit metrics across the seven financial
crises. $N$ denotes the number of selected stocks,
$\beta$ the global transmission coefficient, and
$\alpha$ the effective-network normalization exponent.
$R^2_{\mathrm{mean}}$ denotes the mean stock-level
coefficient of determination, while
$R^2_{\mathrm{population}}$ measures the agreement
between empirical and simulated population-averaged
infection probabilities. MSE denotes the mean
squared error between empirical and simulated
infection probabilities.
}

Figure~\ref{fig:SI_model2} compares the empirical
infection probabilities $\xi_i^{\mathrm{emp}}(t)$
with the corresponding EN-SI trajectories
$\xi_i^{\mathrm{SI}}(t)$ for the seven identified
crises. The inferred parameters and goodness-of-fit
metrics are summarized in
Table~\ref{tab:ENSI_results}.

\paragraph{Individual and collective contagion dynamics.}

The EN-SI model provides a good description of financial
stress propagation across the first six crises
(crises~0-5), capturing both the temporal evolution
of individual infection probabilities and their
collective behavior. In particular, the simulated
trajectories reproduce the main growth patterns
observed in the empirical data, despite differences
in the timing and progression of stress across stocks.

\begin{tabular}{c r c c c c c}
\hline\hline
Crisis & $N$ & $\beta$ & $\alpha$
& $R^2_{\mathrm{mean}}$
& $R^2_{\mathrm{population}}$
& MSE \\
\hline
0 & 136 & 0.587 & 0.974 & 0.896 & 0.998 & 0.010 \\
1 &  85 & 0.573 & 0.974 & 0.814 & 0.916 & 0.021 \\
2 &  78 & 0.456 & 0.989 & 0.779 & 0.996 & 0.022 \\
3 & 112 & 0.446 & 0.979 & 0.822 & 0.993 & 0.018 \\
4 & 110 & 0.572 & 1.049 & 0.825 & 0.980 & 0.017 \\
5 &  90 & 0.622 & 1.024 & 0.861 & 0.996 & 0.017 \\
6 &  17 & 0.319 & 1.164 & 0.558 & 0.921 & 0.045 \\
\hline\hline
\end{tabular}
\end{table*}\label{tab:ENSI_results}

At the individual level, the mean stock-level
coefficients of determination range from
$R^2_{\mathrm{mean}}=0.779$ to $0.896$ for
crises~0-5. The agreement is stronger at the
collective level, with population-level coefficients
of determination ranging from
$R^2_{\mathrm{population}}=0.916$ to $0.998$.

Crisis~6 exhibits a lower agreement at the individual
level, with $R^2_{\mathrm{mean}}=0.558$, although
the model still captures the collective evolution
of the selected stocks reasonably well, with
$R^2_{\mathrm{population}}=0.921$.
As discussed previously, this crisis is characterized
by two successive waves of stress activation,
which complicate its description within a single
contagion framework. Moreover, the relatively small
number of stocks retained after temporal selection
limits the representativeness of the reconstructed
collective dynamics for this particular crisis.
These results indicate that the EN-SI model
captures not only the average evolution of
financial stress but also a substantial part
of the heterogeneity in individual stock
trajectories, using a common transmission
coefficient and a single network normalization
exponent for each crisis.

In fact, we also find that the inferred transmission coefficients
vary between crises, from $\beta=0.319$
to $0.622$, reflecting
differences in the characteristic propagation
timescales.

Furthermore, a notable result is the consistency of the
inferred normalization exponent across crises.
For crises 0-6, the estimated values lie
within the narrow interval
$0.97\leq\alpha\leq1.016$, remarkably
close to the row-normalized case $\alpha=1$.

To further assess the role of network normalization,
we compare the EN-SI model with the
unnormalized case, corresponding to the original
correlation-based interaction matrix ($\alpha=0$). For crises
0-6, the unnormalized model yields mean stock-level
coefficients of determination ranging from $-0.089$ to $0.256$,
compared with $0.558$ to $0.896$ for the EN-SI
model with $\alpha \sim 1$.
A smaller degradation of the agreement with empirical
data is also observed at the population level,
where the coefficients of determination range
from $0.597$ to $0.956$, compared with $0.916$
to $0.998$ for EN-SI.

These findings suggest that the propagation
of financial stress is better described by
an approximately normalized interaction
network than by the original correlation
weights alone. 

Consequently, stronger overall connectivity does not necessarily translate
into a proportionally higher infection rate, while
the relative interaction weights and the structure
of the neighborhood remain essential in determining
the dynamics.

\subsection{Heterogeneous transmission rates vs EN-SI model}
\begin{figure}[!t]
    \centering
\includegraphics[width=0.6\textwidth]
{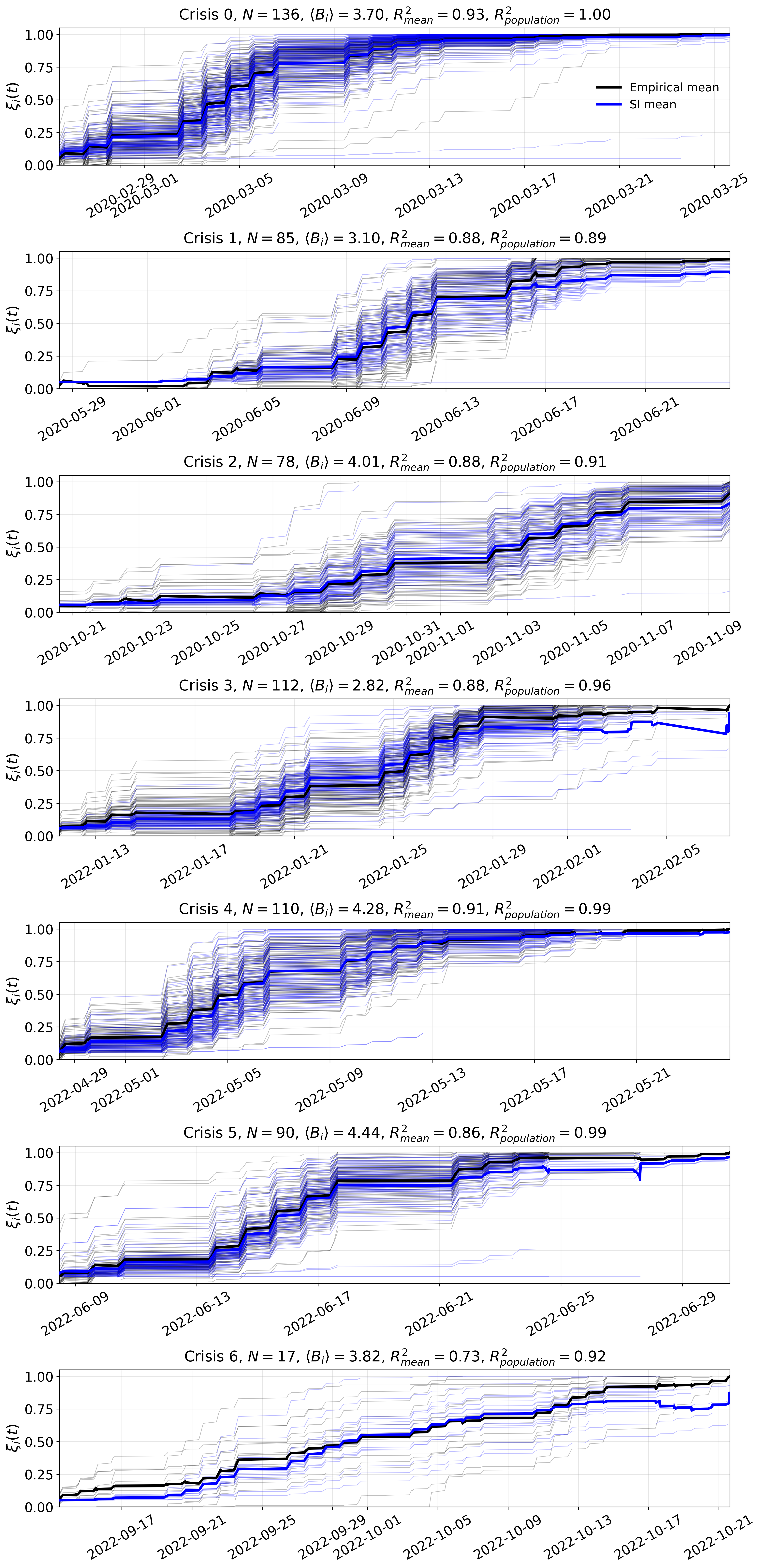}
\caption{
Comparison of empirical infection probability
trajectories (gray) and simulated trajectories
(blue) in the heterogeneous transmission rates.
Thin curves represent individual stocks, while
thick black and blue curves indicate the empirical
and simulated population means, respectively.
}
\label{fig:SI_model1_Bi}
\end{figure}

To assess whether the agreement obtained with the
EN-SI model can be obtained with stock-specific transmission
parameters and an un-normalized adjacency matrix, we consider an alternative formulation
in which each stock is assigned an independent
transmission coefficient $B_i$:
\begin{equation}
\frac{d\xi_i}{dt}
=
B_i[1-\xi_i(t)]
\sum_j A_{ij}\xi_j(t).
\label{eq:SI_heterogeneous}
\end{equation}

As in the EN-SI model, stock-specific activation
times are inferred from the empirical infection
trajectories. The heterogeneous formulation
introduces one transmission coefficient per
selected stock, substantially increasing the
number of fitted parameters compared with the
two global parameters $(\beta,\alpha)$ of EN-SI.
It therefore provides a complementary test
of whether the effective network normalization
captures the dominant features of financial
stress propagation without requiring
independently fitted transmission rates.
\begin{table*}[t]
\centering
\caption{
Inferred transmission coefficients and goodness-of-fit
metrics for the heterogeneous SI model.
$N$ denotes the number of selected stocks,
$\langle B_i\rangle$ and $\sigma_B$ are the
mean and standard deviation of the fitted
transmission coefficients, respectively.
$R^2_{\mathrm{mean}}$ denotes the mean
individual-stock coefficient of determination,
while $R^2_{\mathrm{population}}$ measures
the agreement between empirical and simulated
population-averaged infection probabilities.
}\label{tab:SI_Bi_results}

\begin{tabular}{c r c c c c c}
\hline\hline
Crisis & $N$
& $\langle B_i\rangle$
& $\sigma_B$
& $R^2_{\mathrm{mean}}$
& $R^2_{\mathrm{population}}$
& MSE \\
\hline
0 & 136 & 3.703 & 5.444 & 0.931 & 0.998 & 0.007 \\
1 &  85 & 3.104 & 4.992 & 0.883 & 0.895 & 0.014 \\
2 &  78 & 4.011 & 6.138 & 0.881 & 0.914 & 0.013 \\
3 & 112 & 2.816 & 4.632 & 0.881 & 0.964 & 0.012 \\
4 & 110 & 4.282 & 6.039 & 0.908 & 0.995 & 0.008 \\
5 &  90 & 4.437 & 6.529 & 0.861 & 0.987 & 0.015 \\
6 &  17 & 3.817 & 7.494 & 0.726 & 0.921 & 0.026 \\
\hline\hline
\end{tabular}
\end{table*}

Figure~\ref{fig:SI_model1_Bi} compares the
empirical infection trajectories with those
obtained from the heterogeneous model.
The corresponding goodness-of-fit metrics
are summarized in Table~\ref{tab:SI_Bi_results}.

Across the seven crises, the heterogeneous model achieves
mean stock-level coefficients of determination ranging
from $0.726$ to $0.931$, compared with $0.558$ to $0.896$
for EN-SI. The additional degrees of freedom improve
the individual stock agreement in six of the seven crises,
while both models achieve nearly identical performance
for crisis 5. However, these improvements at the microscopic
level do not systematically translate into a better
description of the collective dynamics. 

In fact, at the population level, the heterogeneous model achieves $R^2$ coefficients ranging from $0.895$ to $0.998$
across the seven crises, compared with $0.916$ to $0.998$
for EN-SI. Hence, the heterogeneous formulation yields slightly lower results at the
population-level: the additional transmission parameters do not provide a systematic improvement in the
collective description of financial stress propagation,
further supporting the relevance of the more parsimonious
EN-SI formulation.


An additional advantage of the EN-SI formulation is that
the calibration of its dynamical parameters simultaneously
yields a reconstruction of the effective interaction
network. Beyond the specific application to financial
contagion, this approach may thus provide a more general
framework for inferring effective interaction networks
from empirical observations of dynamical processes.

\section{Discussion and Conclusions}
\label{sec:discussion}

Our results show that the EN-SI model provides
a quantitative description of financial stress
propagation during the seven identified crisis
episodes. The model reproduces the collective
evolution of empirical infection probabilities
with population-level coefficients of
determination ranging from $0.916$ to $0.998$.
The agreement is also substantial at the
individual stock level, $R^{2}_{\rm mean}=[0.558,0.896]$, supporting that a relatively simple
network based dynamical model can account for
important features of financial stress propagation
at both individual and collective scales.

A particularly interesting result concerns
the inferred normalization exponent $\alpha$,
which ranges from $0.974$ to $1.164$ across
the seven crises, remaining close to unity.
This indicates that the empirical dynamics
favor an effective interaction network
approximately normalized by the weighted
strength of each stock,
\begin{equation}
A_{ij}^{\mathrm{eff}}
\simeq
\frac{A_{ij}}{s_i}.
\end{equation}

Consequently, the relevant network contribution
is approximately the weighted average of the
infection probabilities of neighboring stocks,
rather than their weighted sum.

This finding suggests that the total strength
of a stock's connections does not translate
directly into a proportionally larger exposure
to financial stress. Instead, the relative
distribution of stress within its neighborhood
appears to play an important role in determining
its dynamics. This interpretation complements
previous studies emphasizing the importance
of highly connected stocks in financial
contagion~\cite{chen2023spatiotemporal}.

The comparison with the heterogeneous
transmission model provides an additional
assessment of this interpretation.
Allowing an independent transmission coefficient
$B_i$ for each stock substantially increases
the flexibility of the model and slightly improves
individual-stock agreement but
does not systematically translate into a better
description of collective financial stress
dynamics.

These results support the use of the EN-SI
formulation as a parsimonious description of
financial contagion, suggesting that part
of the apparent heterogeneity in transmission
can be captured through a systematic rescaling
of the baseline interaction network rather
than through stock-specific transmission
coefficients. 

Limitations of the present analysis
should be acknowledged. First, the present approach relies on a fixed
baseline interaction network. In reality,
financial dependencies evolve with market
conditions, and crisis episodes may modify
both the intensity and direction of interactions.
A natural extension would therefore involve
time-dependent effective networks, potentially
constructed from directed statistical influence
or causal inference methods rather than
symmetric correlations. Accounting for explicit
time delays in the transmission of financial stress
would, however, require extending the microscopic
stochastic formulation and revisiting the mean-field approximation in Eqs.~(34)-(36), potentially
incorporating correlations between infection states
at different times.

Second, the empirical infection probabilities
are inferred from a normalized financial
stress observable. They should be understood
as operational proxies for financial stress
activation rather than directly observed
infection states. Their interpretation
depends on the chosen stress measure,
the calibration procedure, and the definition
of crisis and reference periods.

Despite these limitations, the EN-SI framework
offers a possible route toward connecting
empirical financial time series with microscopic
models of collective risk propagation.
Remarkably, with only two global dynamical
parameters per crisis, the model
captures important features of financial
stress propagation at both individual and
collective scales.

Finally, beyond financial contagion, this approach offers a
broader methodological perspective for inferring
effective interaction networks in complex systems
by calibrating a baseline network against empirical
observations of their dynamics.

\vspace{6pt}

\subsection*{Author contributions}
Investigation of the dataset and methods, I.A. and T.F.;
Review and editing, I.A.;
Conceptualization, methodology, formal analysis,
and writing original draft preparation, I.A.;
All authors have read and agreed to the
published version of the manuscript.

\subsection*{funding}
This research received no external funding

\subsection*{data availability}
{Dataset and codes used in this study will
be made publicly available at \url{https://github.com/IxandraAchitouv/XXX}, upon publication along with the codes used to generate the figures.}


\bibliographystyle{apsrev4-2}
\bibliography{financial_contagion_references}

\end{document}